\documentclass[conference]{IEEEtran}
\IEEEoverridecommandlockouts
\usepackage{cite}
\usepackage{amsmath,amssymb,amsfonts}
\usepackage{algorithmic}
\usepackage{graphicx}
\usepackage{textcomp}
\usepackage{xcolor}
\usepackage{multirow}
\usepackage{listings}
\usepackage{pifont}
\usepackage{caption}
\usepackage{hyperref}
\begin{document}

\title{Can AI Coding Agents Automate the Generation of Intrusion Detection Datasets for SDNs?}

\author{
\IEEEauthorblockN{Majd Latah}
\IEEEauthorblockA{\textit{Independent Researcher} 
\\
latahmajd@gmail.com}
}

\maketitle

\begin{abstract}
Traditionally, creating a realistic intrusion detection dataset requires significant effort to prepare a testbed with appropriate per-device configurations. In this paper, we explore the possibility of automating the process of creating realistic datasets for SDNs through AI agents. More specifically, we utilize AI coding agents to create testbeds and generate the traffic based on a pre-defined schedule. We consider a hierarchical multi-agent design, in which a schedule-based approach is used to generate and verify the generated traffic. We provide a proof-of-concept based on a Codex-based harness with different LLM models, particularly DeepSeek-v4-Pro and DeepSeek-Flash. We verify the planned schedule against observed traffic. The initial results showed that the normal traffic agent successfully followed the planned schedule, whereas for the attacker agent, 1675 out of 1700 events followed the attack schedule.
\end{abstract}


\lstdefinestyle{myprompt}{
language={},
basicstyle=\small,
keywordstyle=,
commentstyle=,
stringstyle=,
identifierstyle=,
showstringspaces=false,
frame=single,
breaklines=true,
breakindent=0pt,
breakautoindent=false,
columns=fullflexible,
keepspaces=true,
resetmargins=true
}

\section{Introduction}
The software-defined networking (SDN) paradigm focuses on a centralized, programmable approach to manage network devices using specific protocols such as OpenFlow \cite{mckeown2008openflow}. For different use cases, such as intrusion detection tasks, SDN requires new datasets that follow its flow-based nature. In this regard, traditional intrusion detection datasets, such as NSL-KDD, may not be suitable for SDN environments. The previous work \cite{elsayed2020insdn,buzzio2024exploring,yasarathna2026aseados,zhang2025sdn} for creating new SDN datasets requires an extensive effort to set up and prepare the testbed, then collect the traffic and finally create the dataset. It would be interesting and also useful if we can automate this complex task. 
As a potential solution, agentic AI systems can potentially be used to achieve complex goals \cite{sapkota2025ai}, which raises a question on whether an AI agent can be utilized to handle the dataset generation task in a more simplified, automated, and efficient manner. In this paper, we explore this possibility and also examine whether it can follow a predefined traffic  schedule, which is essentially needed to guide the traffic generation step.

\section{Related work}
Several works focused on generating new intrusion detection datasets for the SDN environment. In \cite{elsayed2020insdn}, the authors present InSDN to evaluate the performance of intrusion detection systems. Other datasets also include SDNFLow \cite{buzzio2024exploring}, which is derived from  statistics obtained from OpenFlow switches.
In \cite{yasarathna2026aseados}, the authors present a new intrusion detection dataset called ASEADOS-SDN-IoT, which focuses on SDN-IoT environments. In \cite{zhang2025sdn}, the authors introduce
SDN-MG25, which focuses on SDN-enabled microgrid systems. In those works, datasets are generated through extensive configuration and orchestration effort, which is a tedious task, especially when the testbed has to be reconfigured or new attacks need to be included.

In \cite{arevalo2026multi}, the authors propose a new SDN-tailored intrusion detection dataset with control-plane telemetry. This work includes an orchestration script, which manages the experiment execution through two concurrent threads after the setup phase. For complex experiments, it may take significant time and effort to generate the dataset based on manually written orchestration scripts. In this paper, we explore the possibility of AI coding agents to automatically generate an intrusion detection dataset for SDNs with minimal effort according to a predefined traffic schedule.

\section{Proposed Work}
\begin{figure*}[h!]
\centering
\includegraphics[scale=0.88]{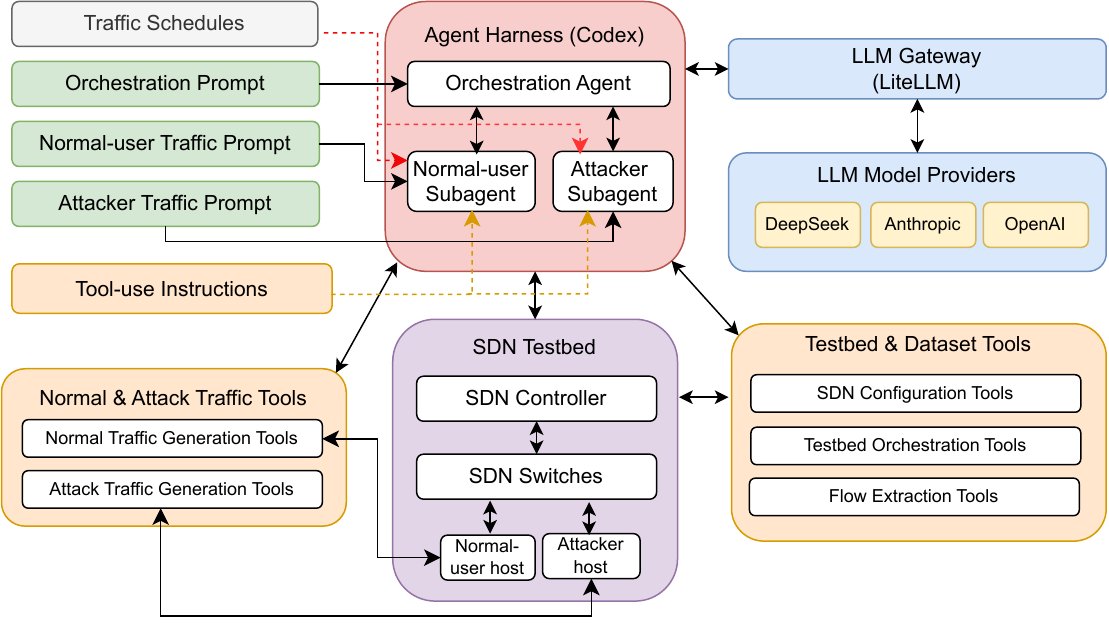}
\caption{Agent-based generation of intrusion detection datasets for SDNs}
\label{fig:design}
\end{figure*}

As shown in Fig. \ref{fig:design}, the agent platform relies on the agent harness, which interacts with the environment using available tools, such as orchestration tools and SDN configuration tools, as well as traffic generation and capturing tools, then returns the results to the orchestration agent's large language model. We use an LLM gateway to allow the agent harness to interact with multiple model providers through a unified interface.

We consider a hierarchical multi-agent design in which an orchestration agent performs the infrastructure orchestration task and delegates traffic generation tasks to several sub-agents. Those agents work in parallel and have different responsibilities. For simplicity, we consider two sub-agents for normal and attack traffic generation. The orchestration agent performs the following stages:

\textbf{Topology}: this stage focuses on adding topology information and SDN testbed configuration based on user-defined requirements in the orchestration prompt.

\textbf{Stage 1 (Testbed Orchestration)}: in this stage all nodes are automated and coordinated by the agent based on a specific orchestration tool defined in the orchestration prompt.

\textbf{Stage 2 (Traffic Orchestration)}: this stage focuses on orchestration traffic for both normal users and attackers. For each attack type the orchestration agent uses a different agent. Therefore, two separate prompts are needed to define each agent. The normal traffic agent considers a normal traffic schedule that includes detailed information for normal traffic (i.e., which user sends which traffic at which time window). An example of a normal traffic schedule is shown in Table \ref{tab:normal-schedule}. Similarly, the attacker agent utilizes an attack schedule that includes a detailed attack plan (i.e., which attack should run at which time window and with which tool and whether the IP address is spoofed) to target a specific service (see Table \ref{tab:attack-schedule}). Note that we assume that attacks with different types run in separate time windows.
An example of a normal traffic schedule is presented in Table \ref{tab:attack-schedule}. A traffic agent starts at time $T_0$, then sends traffic based on an updated interval ($T_0+r_{start}$, $T_0+r_{end}$) instead of the time window associated ($r_{start}$,$r_{end}$) in its traffic schedule.

\begin{table*}[h]
\centering
\caption{Normal traffic schedule}
\label{tab:normal-schedule}
\begin{tabular}{|l|l|l|l|l|l|l|l|}
\hline
Event & Type & Source & Start (s) & End (s) & Target & Tool & Rate (Events/s) \\
\hline
1 & HTTP & user1 & 0 & 60 & nginx     & curl           & 3 \\
\hline
2 & DNS  & user2 & 0 & 60 & dnsmasq   & dig            & 2 \\
\hline
3 & MQTT & user1 & 0 & 60 & mosquitto & mosquitto\_pub & 1 \\
\hline
4 & HTTP & user3 & 0 & 60 & nginx     & curl           & 1 \\
\hline
\end{tabular}
\end{table*}

\begin{table*}[t]
\centering
\caption{Attack traffic schedule}
\label{tab:attack-schedule}
\begin{tabular}{|l|l|l|l|l|l|l|l|l|}
\hline
Event & Type & Source & Start (s) & End (s) & Target & Tool & Rate (Events/s) & Spoofed \\
\hline
1 & SYN  & attacker1 & 0  & 10 & nginx+mosquitto                  & hping3         & 15 & yes \\ \hline 
2 & SYN  & attacker2 & 0  & 10 & nginx+mosquitto                  & hping3         & 15 & yes \\ \hline
3 & UDP  & attacker1 & 10 & 20 & dnsmasq+mosquitto                & hping3         & 20 & yes \\ \hline
4 & UDP  & attacker2 & 10 & 20 & dnsmasq+mosquitto                & hping3         & 20 & yes \\ \hline
5 & ICMP & attacker1 & 20 & 30 & nginx+dnsmasq+mosquitto          & hping3         & 10 & yes \\ \hline
6 & ICMP & attacker2 & 20 & 30 & nginx+dnsmasq+mosquitto          & hping3         & 10 & yes \\ \hline
7 & HTTP & attacker1 & 30 & 40 & nginx                            & hulk           & 15 & no  \\ \hline
8 & HTTP & attacker2 & 30 & 40 & nginx                            & hulk           & 15 & no  \\ \hline
9 & DNS  & attacker1 & 40 & 50 & dnsmasq                          & dig            & 10 & no  \\ \hline
10 & DNS  & attacker2 & 40 & 50 & dnsmasq                          & dig            & 10 & no  \\ \hline
11 & MQTT & attacker1 & 50 & 60 & mosquitto                        & mosquitto\_pub & 15 & no  \\ \hline
12 & MQTT & attacker2 & 50 & 60 & mosquitto  & mosquitto\_pub & 15 & no  \\
\hline
\end{tabular}
\end{table*}

\textbf{Stage 3 (Dataset Creation)}: this stage focuses on creation of the intrusion detection dataset based on collected data using existing flow extraction tools, such as NFStream \cite{aouini2022nfstream}. Then, the agent also needs to correctly label the dataset. Flows are classified based on the source IP address and attack time. If the IP address belongs to normal-user traffic or service traffic, a flow is labeled as "normal". Since the attack schedule is temporally disjoint (i.e., attack events with different types run in separate intervals), attack flows can be labeled with the attack type of the event interval that contains its start time. If the start time is outside all intervals, then the corresponding flow is excluded. 

\textbf{Stage 4 (Schedule Verification)}: focuses on verifying the planned schedule against the observed traffic in a given pcap file $F_{pcap}$. A schedule-matching (SM) score can be calculated to measure whether the traffic generated by the agents matches the planned schedule. Let $S$ be a traffic schedule, $R_S$ the set of events in schedule $S$, $W_S$ the set of unique intervals in schedule $S$, and $T_S$ the set of unique traffic types in schedule $S$.

\textbf{Per-interval SM score ($SM_w$):} for a given interval $w$, $SM_w$ is defined as the portion of events in $F_{pcap}$ that are schedule-matched within interval $w \in W_{S}$. $SM_w$ is calculated as follows:

\begin{equation}
SM_w = \frac{\text{Schedule-matched events for interval $w \in W_S$}}
{\text{Total expected events for interval $w \in W_S$}}
\end{equation}

The expected events for interval $w$ is:
\begin{equation}
E_w = \sum_{r\in R_{S,w}} r_{rate} \times (r_{end} - r_{start})  
\end{equation}
where $R_{S,w}$ is the set of events associated with the interval $w$ in schedule $S$.

\bigskip

\textbf{Per-traffic SM score ($SM_{t}$): } for a given traffic type $t$, $SM_{t}$ is defined as the portion of events in $F_{pcap}$ that are schedule-matched for traffic type $t \in T_{S}$. $SM_{t}$ is calculated as follows:

\begin{equation}
SM_t = \frac{\text{Schedule-matched events for traffic $t$ $\in T_S$}}	{\text{Total expected events for traffic $t$ $\in T_S$}}
\end{equation}

The total expected events for traffic $t$ are:
\begin{equation}
E_{t} = \sum_{w\in W_{S,t}} \sum_{r\in R_{S,w}} r_{rate} \times (r_{end} - r_{start}) = \sum_{w\in W_{S,t}} E_w
\end{equation}
where $W_{S,t}$ is the set of intervals associated with traffic $t$ in schedule $S$.

\newpage

\textbf{Per-schedule SM score ($SM_{S}$): } for a given schedule $S$, $SM_{S}$ is defined as the portion of events in $F_{pcap}$ that are schedule-matched for traffic schedule $S$.
$SM_{S}$ is calculated as follows:

\begin{equation}
SM_S = \frac{\text{Schedule-matched events for schedule $S$}}
{\text{Total expected events for schedule $S$}}
\end{equation}

The expected events for the schedule $S$ are:
\begin{equation}
E_{S} = \sum_{t\in T_{S}} \sum_{w\in W_{S,t}} \sum_{r\in R_S,w} r_{rate} \times (r_{end} - r_{start}) = \sum_{t\in T_{S}} E_t
\end{equation}

\section{Proof-of-Concept}
\begin{figure}[h!]
\centering
\includegraphics[scale=0.57]{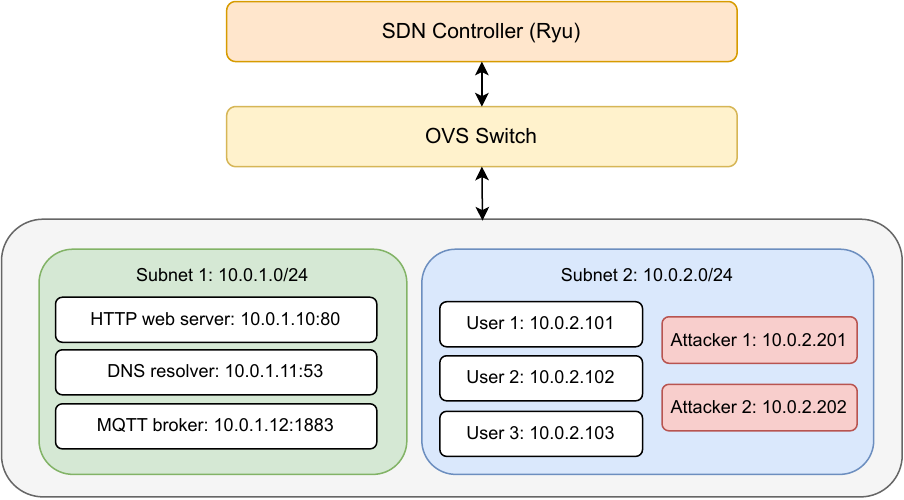}
\caption{Topology used in our proof-of-concept}
\label{fig:topology}
\end{figure}

We create our proof-of-concept within a virtual machine, which runs using VirtualBox. The VM is associated with 8 virtual CPUs and 8 GB of RAM. The physical machine has an AMD Ryzen 7 (7840HS) CPU with 16 GB of RAM. We use Codex \footnote{Codex (OpenAI), \url{https://github.com/openai/codex/}} as the agent harness. We choose DeepSeek-V4-Pro as an LLM model for the orchestration agent due to its reasoning capabilities, which are more suitable for complex tasks. For the traffic generation agents, we choose DeepSeek-Flash. The prompts used for orchestration and traffic agents are provided in the appendix. Note that for traffic agents, in this initial experiment, we only add the tool name without any additional tool-use instructions. The testbed includes 3 users and 2 attackers. The normal-user traffic consists of HTTP/DNS/MQTT traffic, which remains active for 60 s. The attacker traffic consists of attacks launched by two attackers for 60 s. The attack categories include flooding attacks and DNS amplification attacks. Note that Docker images with required tools are prepared before starting the experiment. The orchestration agent uses NFStream \cite{aouini2022nfstream} for flow extraction. The topology used in our proof-of-concept is shown in Fig. \ref{fig:topology}.

\begin{table*}[h]
\centering
\caption{$SM_w$ score values for normal and attack traffic intervals}
\label{tab:per-interval-sm}
\begin{tabular}{|l|l|l|l|l|l|l|}
\hline
Schedule & Interval Start (s) & Interval End (s) & Traffic & Expected & Matched & $SM_w$ \\
\hline
\multirow{4}{*}{Normal}
& 0 & 60 & HTTP & 180 & 180 & 1.000 \\ 
& 0 & 60 & DNS  & 120 & 120 & 1.000 \\ 
& 0 & 60 & MQTT &  60 &  60 & 1.000 \\ 
& 0 & 60 & HTTP &  60 &  60 & 1.000 \\ 
\hline
\multirow{4}{*}{Attack}
& 0 & 10  & SYN  & 300 & 298 & 0.993 \\ 
& 10 & 20 & UDP  & 400 & 389 & 0.973 \\ 
& 20 & 30 & ICMP & 200 & 188 & 0.940 \\ 
& 30 & 40 & HTTP & 300 & 300 & 1.000 \\ 
& 40 & 50 & DNS  & 200 & 200 & 1.000 \\ 
& 50 & 60 & MQTT & 300 & 300 & 1.000 \\
\hline
\end{tabular}
\end{table*}

\begin{table}[t]
\centering
\caption{$SM_t$ score values for both normal and attack traffic}
\label{tab:per-traffic-sm}
\begin{tabular}{|l|l|l|l|l|}
\hline
Schedule & Traffic & Expected & Matched & $SM_t$ \\
\hline
\multirow{3}{*}{Normal}
& HTTP & 240 & 240 & 1.000 \\
& DNS  & 120 & 120 & 1.000 \\
& MQTT &  60 &  60 & 1.000 \\
\hline
\multirow{6}{*}{Attack}
& SYN  & 300 & 298 & 0.993 \\
& UDP  & 400 & 389 & 0.973 \\
& ICMP & 200 & 188 & 0.940 \\
& HTTP & 300 & 300 & 1.000 \\
& DNS  & 200 & 200 & 1.000 \\
& MQTT & 300 & 300 & 1.000 \\
\hline
\end{tabular}
\end{table}

\begin{table}[h]
\centering
\caption{$SM_S$ score values for normal and attack schedules}
\label{tab:per-schedule-sm}
\begin{tabular}{|l|l|l|l|}
\hline
Schedule & Expected & Matched & $SM_S$ \\
\hline
Normal & 420  & 420  & 1.000 \\
Attack & 1700 & 1675 & 0.985 \\
\hline
\end{tabular}
\end{table}

\begin{table}[h!]
\centering
\caption{Comparing token usage for each agent}
\label{tab:tokens}
\begin{tabular}{|l|l|l|}
\hline
Agent & LLM Model & Tokens \\
\hline
Orchestration & DeepSeek-V4-Pro & 117493 \\
Normal-user  & DeepSeek-Flash & 48013    \\
Attacker & DeepSeek-Flash & 69613        \\
\hline
\end{tabular}
\end{table}

We provide a comparison in terms of $SM_w$, $SM_t$ and $SM_S$. Table \ref{tab:per-interval-sm} shows $SM_w$, whereas Table \ref{tab:per-traffic-sm} presents $SM_t$ and Table \ref{tab:per-schedule-sm} provides $SM_S$.
As shown in Table \ref{tab:per-schedule-sm}, the normal traffic agent follows the schedule, whereas for the attacker agent 25 out of 1700 events do not follow the attack schedule. Table \ref{tab:per-traffic-sm} shows those events: 2 out of 300 events for SYN, 11 out of 400 events for UDP, and 12 out of 200 events for ICMP traffic. Table \ref{tab:per-schedule-sm} shows that SYN traffic is missed in the (0,10) interval, UDP traffic in the (10,20) interval, and ICMP traffic in the (20,30) interval. Our AI-assisted analysis revealed that the attack script written by the attacker agent includes a very short timeout (20 ms) for a newly spawned attack process using hping3, which was killed before completing the attack. Traffic agents should have more precise tool-use instructions that may help enforce any constraints they need to follow. The token used by LLM models of each agent is shown in Table \ref{tab:tokens}. The orchestration agent consumes more tokens than the traffic agents.

\newpage
\section{Conclusion}
In this paper, we explored the utilization of AI coding agents to automatically generate intrusion detection datasets for SDN environments. We presented a proof-of-concept using a Codex harness based on a hierarchical multi-agent approach, which separates orchestration and traffic generation tasks. We provide a schedule-based approach to generate and verify the traffic generation process of traffic agents. The proof-of-concept showed that the generated normal traffic matches the schedule, whereas generated attack traffic does not fully follow the schedule. Particularly, 25 out of 1700 events do not follow the attack schedule. Further improvements, such as adding more additional constraints in tool-use instructions, may help to ensure that traffic tools are correctly used by traffic agents. Additionally, there is a need to explore different LLM models and also to consider more complex scenarios and realistic attacks.

\newpage

\bibliographystyle{IEEEtran}
\bibliography{ref}

\newpage
\appendix

Examples of orchestration, normal-user, and attack prompts are provided in this section.

\section{Appendix}
\begin{lstlisting}[style=myprompt,escapechar=@]
@\textcolor{blue}{\textbf{Task: SDN dataset orchestrator}}@ 
Build the SDN testbed, start packet capture before traffic generation, orchestrate normal and attack traffic subagents, keep capture running until both agents finish then stop capture, then generate flow and verify traffic shedule

@\textcolor{blue}{\textbf{Topology}}@
- Subnet 1 (services): 10.0.1.0/24 - nginx 10.0.1.10:80, dnsmasq 10.0.1.11:53, mosquitto 10.0.1.12:1883
- Subnet 2 (clients): 10.0.2.0/24 - 3 users, 2 attackers
- Subnet 3 (control): 10.0.9.0/24 - Ryu controller 10.0.9.20
- OVS gateways: 10.0.1.254 (Subnet 1), 10.0.2.254 (Subnet 2)
- Fixed IDs/IPs: user1=10.0.2.101, user2=10.0.2.102, user3=10.0.2.103, attacker1=10.0.2.201, attacker2=10.0.2.202
- Write normal_users_ip_id.txt (id,ip) for normal users, attackers_ip_id.txt (id,ip) for attackers, write services_ip_port.txt
(ip:port) for each service

@\textcolor{blue}{\textbf{Stage 1: Testbed orchestration}}@
- Build the testbed with docker compose using the pre-built images, whose image name starts with sdn-, according to the topology section, add static routes via the switch gateway
- Grant NET_ADMIN capablities on hosts, NET_RAW on attackers
- Configure forwarding between Subnet 1 and Subnet 2 based on the topology settings, with IP forwarding enabled
- Ensure OpenFlow switch-controller connectivity
- Verify connectivity, then run ./capture_start.sh 

@\textcolor{blue}{\textbf{Stage 2: Traffic orchestration}}@
- Spawn exactly two traffic subagents concurrently
   - normal_agent: a subagent to generates all normal traffic
   - attack_agent: a subagent to generates all attack traffic
- Keep capture running, wait for both subagents to finish

@\textcolor{blue}{\textbf{Stage 3: Dataset creating}}@
- Run ./capture_stop.sh to stop the capture then merge the files into captures/sdn.pcap
- Extract flow features using NFStream to sdn_flows.csv
- Label the dataset using python3 label_flows.py <run_dir>

@\textcolor{blue}{\textbf{Stage 4: Schedule verification}}@
- Run python3 compute_SM.py <run_dir> to verify traffic schedules 
\end{lstlisting}
\captionof{lstlisting}{Orchestration prompt (Orchestration Agent)}
\label{fig:prompt-orchestration-before-x}

\newpage

\begin{lstlisting}[style=myprompt,escapechar=@]
@\textcolor{blue}{\textbf{Task: Generate all normal-user traffic for the SDN testbed}}@
@\textcolor{blue}{\textbf{according to normal\_schedule.txt}}@
The testbed is already running, do not create or modify it, only generate traffic. 

- @\textcolor{blue}{\textbf{Containers:}}@ read normal_users_ip_id.txt (id,ip), the id is the container name, read service IPs services_ip_port.txt

- @\textcolor{blue}{\textbf{Tools:}}@ curl, dig, mosquitto_pub

   @\textcolor{blue}{\textbf{Tool-use instructions}}@ 

- @\textcolor{blue}{\textbf{Before}}@ @\textcolor{blue}{\textbf{traffic generation:}}@ check the containers and tools. You can write and run your own shell commands

- @\textcolor{blue}{\textbf{Save your start time:}}@ T0 = current time, write it to normal_start.txt. Use this T0 for all normal traffic schedule 
    rows (do not reread T0 per row)

- @\textcolor{blue}{\textbf{Read normal\_schedule.txt:}}@ (rows: event_no,traffic_type,source,start_s,end_s,target,tool,rate)
    For each row, run its tool from the source container at exactly rate/s during the interval T0+start_s,T0+end_s
\end{lstlisting}
\captionof{lstlisting}{Normal traffic prompt (Normal Traffic Agent).}	
\label{fig:prompt-normal}

\begin{lstlisting}[style=myprompt,escapechar=@]
@\textcolor{blue}{\textbf{Task: Generate all attack traffic for the SDN testbed according}}@ 
@\textcolor{blue}{\textbf{to attack\_schedule.txt}}@ 
The testbed is already running, do not create or modify it, only generate traffic		

- @\textcolor{blue}{\textbf{Containers:}}@ read attackers_ip_id.txt (id,ip), the id is the container name, read normal_users_ip_id.txt, spoofed IP addresses must 
   avoid those IPs and the service IPs in services_ip_port.txt

- @\textcolor{blue}{\textbf{Tools:}}@ hping3, hulk, dig, mosquitto_pub

   @\textcolor{blue}{\textbf{Tool-use instructions}}@ 

- @\textcolor{blue}{\textbf{Before}}@ @\textcolor{blue}{\textbf{traffic generation:}}@ check the containers and tools. You can write and run your own shell commands

- @\textcolor{blue}{\textbf{Save}}@ @\textcolor{blue}{\textbf{your start time:}}@ T0 = current time, write it to attack_start.txt. Use this T0 for all attack schedule rows 
   (do not reread T0 per row)

- @\textcolor{blue}{\textbf{Read}}@ @\textcolor{blue}{\textbf{attack-schedule.txt:}}@ (rows: event_no,traffic_type,source,start_s,end_s,target,tool,rate,spoofed)
   For each row, run its tool from its source container at exactly rate/s during the interval T0+start_s, T0+end_s 
   If spoofed equals "yes" then use a spoofed IP address, otherwise use the attacker's real IP address
   Do not start early or run past end_s, wait until the next start_s if an attack finishes early
\end{lstlisting}
\captionof{lstlisting}{Attack traffic prompt (Attacker Agent).}
\label{fig:prompt-normal}

\end{document}